\pdfoutput=1
\documentclass[9pt,twocolumn,twoside]{pnas-new}

\usepackage{bm}                                 %
\usepackage{mathtools}                          %
\usepackage{subcaption}
\usepackage{siunitx}

\usepackage{xr}
\makeatletter

\newcommand*{\addFileDependency}[1]{%
\typeout{(#1)}%
\@addtofilelist{#1}
\IfFileExists{#1}{}{\typeout{No file #1.}}
}\makeatother

\makeatletter
\long\def\XR@test#1#2#3#4\XR@{%
  \ifx#1\newlabel\expandafter\@firstoftwo\else\expandafter\@secondoftwo\fi
  {\newlabel{\XR@prefix#2}{#3}}%
  {\ifx#1\@input\expandafter\@firstofone\else\expandafter\@gobble\fi
   {\edef\XR@list{\XR@list#2\relax}}}%
  \ifeof\@inputcheck\expandafter\XR@aux
  \else\expandafter\XR@read\fi}
\makeatother


\templatetype{pnasresearcharticle} %
\DeclarePairedDelimiter{\abs}{\lvert}{\rvert}

\title{Mechanical metamaterials enable analog reprogrammable robotic navigation}

\author[1,\dag]{Giovanni Bordiga}
\author[2,\dag]{Cyrill B\"osch}
\author[3,1,\dag]{Connor M. McCann}
\author[4,1]{Michelle C. Yuen}
\author[1]{Benjamin Y. Brown}
\author[5]{Sina Jafarzadeh}
\author[1]{Francesco Mottes}
\author[2]{Ryan P. Adams}
\author[1]{Conor J. Walsh}
\author[1]{Robert J. Wood}
\author[1]{Michael P. Brenner}
\author[1,*]{Katia Bertoldi}

\affil[1]{John A. Paulson School of Engineering and Applied Sciences, Harvard University, Cambridge, MA 02138, USA}
\affil[2]{Department of Computer Science, Princeton University, Princeton, NJ 08540, USA}
\affil[3]{Department of Robotics Engineering, Worcester Polytechnic Institute, Worcester, MA 01609, USA}
\affil[4]{Department of Mechanical \& Industrial Engineering, Montana State University, Bozeman, MT 59717, USA}
\affil[5]{SDU Soft Robotics, Biorobotics section, The Maersk McKinney Moller Institute, University of Southern Denmark, Odense 5230, Denmark}
\leadauthor{Bordiga}

\authorcontributions{
G.B., C.B. and C.M.M. conceived the project.
G.B. and S.J. designed and fabricated the metamaterial structures.
S.J. and M.C.Y. designed, fabricated and developed the sensorization of the metamaterial structures.
C.M.M., M.C.Y. and B.Y.B. designed and fabricated the robot.
G.B., C.M.M. and M.C.Y. performed the experiments.
G.B., C.B. and F.M. developed the models and simulations and performed the optimizations.
G.B., C.B., C.M.M., M.C.Y. and K.B. analyzed the data.
G.B., C.B., C.M.M., S.J., F.M. and K.B. wrote the paper.
M.C.Y., R.P.A., C.J.W., R.J.W., M.P.B. and K.B. reviewed and edited the paper.
R.P.A., C.J.W., R.J.W., M.P.B. and K.B. supervised the work in their groups.
All authors discussed the results and commented on the manuscript.
}
\authordeclaration{The authors declare no competing interests.}
\equalauthors{\textsuperscript{\dag}These authors contributed equally: Giovanni Bordiga, Cyrill B\"osch, Connor M. McCann.}
\correspondingauthor{\textsuperscript{*}To whom correspondence should be addressed. E-mail: \href{mailto:bertoldi@seas.harvard.edu}{\texttt{bertoldi@seas.harvard.edu}}}


\begin{abstract}
Progress toward intelligent matter requires closing the sense-compute-act loop~\cite{kaspar2021rise}: materials must autonomously transform environmental inputs into behavior while allowing that behavior to be reprogrammed without redesigning their structure.
Processor-free machines can respond directly to contact~\cite{drotman2021electronicsfree,mousa2026multifunctional,zhao2022twisting,xi2024emergent,kamp2025reprogrammable,yan2023origamibased}, but their responses are typically encoded in their physical architecture.
Physical reservoir computing (PRC) offers a route to reprogrammability by harnessing the intrinsic nonlinear dynamics of a fixed physical system, with the desired computational function specified by a trainable linear readout~\cite{nakajima2020physical,tanaka2019recent}.
In robotics, PRC has been used to control internally defined targets such as gaits~\cite{caluwaerts2013locomotion,bhovad2021physical,zhao2013spine,hasegawa2024takorobo}, while applications in mechanical metamaterials have focused on inference tasks~\cite{wang2023building,zhang2023embodying,moghaddaszadeh2024mechanical}.
Its use to transform environmental interactions directly into a programmable control policy, however, remains largely unexplored.
Here, we first show that a mechanical metamaterial with a few embedded sensors and a linear readout acts as a distributed tactile sensor.
We then integrate such a metamaterial with a three-wheeled mobile platform to realize a machine that senses contact through structural deformation and uses that deformation to compute a nonlinear control response, enabling autonomous, programmable navigation.
In our closed-loop architecture, the metamaterial provides the nonlinear transformation, while an onboard analog circuit implements the linear readout using a few variable resistors.
The readout gains are trained offline and deployed in hardware, allowing the robot to operate without a digital processor in the feedback loop.
This approach connects mechanical metamaterials and robotics by using the machine body to perform distributed sensing and nonlinear information processing, coupled to a compact, reprogrammable analog controller.
\end{abstract}

\dates{This manuscript was compiled on \today}

\begin{document}

\maketitle
\thispagestyle{firststyle}
\ifthenelse{\boolean{shortarticle}}{\ifthenelse{\boolean{singlecolumn}}{\abscontentformatted}{\abscontent}}{}

\noindent
Mechanical metamaterials (MMs) use carefully designed architectures to achieve unconventional mechanical responses~\cite{bertoldi2017flexible,xia2022responsive, jiao2023mechanical}.
Initially developed to realize exotic properties, including auxetic behavior~\cite{grima2000auxetic,bertoldi2010negative} and topologically protected wave propagation~\cite{cha2018experimental}, MMs have since evolved to enable robotic functionalities such as object manipulation~\cite{janbaz2024diffusive}, mechanical logic and computation~\cite{elhelou2022mechanical,mei2021mechanical,ion2017digital,yasuda2021mechanical,alu2025roadmap,zheng2025metamaterial} and tactile sensing~\cite{mohammadi2021flexible,gong2021metasense,riley2022neuromorphic,xu2025sandwich}.
Taken together, these advances suggest that a material could potentially sense, compute, and act.
To date, however, these functions have been realized independently, with human designers programming specific responses at fabrication time and external computers interpreting outputs.
Specifically, mechanical computing platforms are designed for a fixed set of mathematical operations, defined by the structure itself~\cite{elhelou2022mechanical,mei2021mechanical,ion2017digital,yasuda2021mechanical,alu2025roadmap,zheng2025metamaterial}, while tactile metamaterials rely either on dense sensor arrays~\cite{mohammadi2021flexible,gong2021metasense,riley2022neuromorphic} or on machine-learning models running on off-board computers to interpret the measured signals~\cite{xu2025sandwich}.

\begin{figure}[htb]
    \centering
    \includegraphics[width=\linewidth]{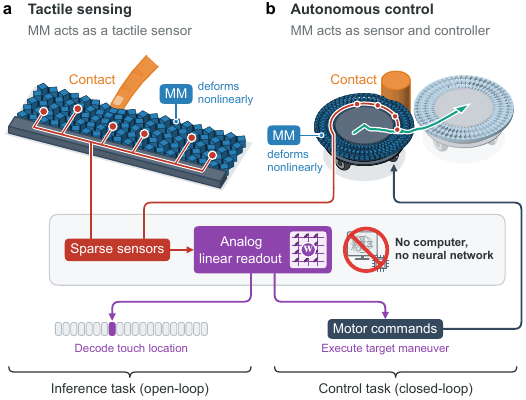}
    \caption{\textbf{A mechanical metamaterial senses contact and controls a robot through a simple linear readout.}
        \textbf{a}, Tactile sensing. A finger pressed on a planar MM deforms it nonlinearly; a few embedded sensors measure the deformation, and a linear readout of their signals identifies the touch location. Nothing feeds back to the MM: the loop is open.
        \textbf{b}, Autonomous control. The same architecture, wrapped into a ring around a mobile robot, deforms on contact with an obstacle. The same kind of readout now outputs the motor commands; the motion that follows changes the contact, which closes the loop and lets the robot execute a target maneuver.
        In both cases the MM supplies the nonlinearity, and what follows the sensors is a linear readout simple enough for an analog circuit, without the need for a computer or neural network.
    }
    \label{fig:fig_1}
\end{figure}

Here, we demonstrate  that a flexible MM with a few embedded sensors can sense contact and control a robot through a simple linear readout (Fig.~\ref{fig:fig_1}).
We focus on MMs composed of rotating units~\cite{grima2000auxetic,bertoldi2010negative}, whose architectures have been shown to support programmable mechanical responses~\cite{bordiga2024automated} and sensing capabilities~\cite{na2026sensing}.
First, we show that a planar MM acts as a distributed tactile sensor, in which a linear readout of the sensor signals identifies the touch location (Fig.~\ref{fig:fig_1}a).
We then wrap the same architecture into a ring around a three-wheeled mobile platform and send the same kind of readout, implemented in an analog circuit, to the motors (Fig.~\ref{fig:fig_1}b).
Closing the loop in this way lets the MM simultaneously sense contact and perform nonlinear control computations, autonomously translating contact signals into programmable navigation without a computer or neural network.

\section*{Distributed tactile sensing in flexible mechanical metamaterials}
\begin{figure*}[htb]
    \centering
    \includegraphics[width=\textwidth]{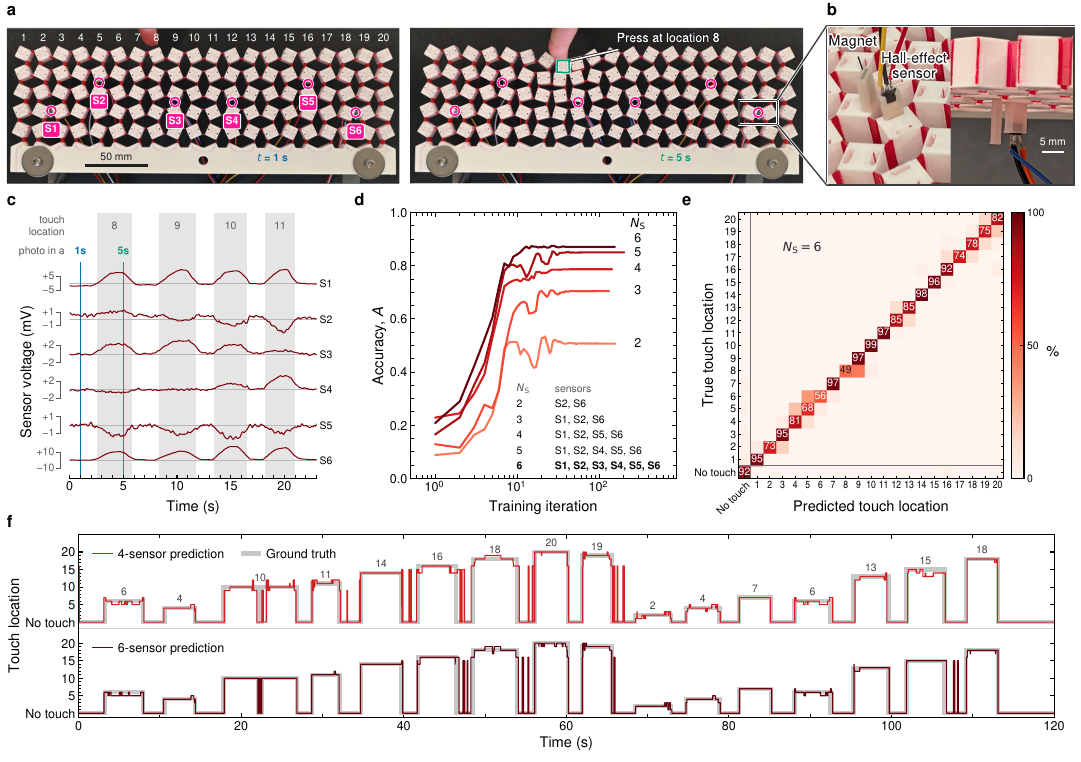}
    \caption{\textbf{A mechanical metamaterial acts as a distributed tactile sensor.}
        \textbf{a}, Planar MM with 20 touch locations along its free edge and six embedded Hall-effect sensors (S1--S6). Photographs from a training recording, taken before (left, $t=\qty{1}{\second}$) and during (right, $t=\qty{5}{\second}$) a finger press at location 8.
        \textbf{b}, Close-up of the sensor boxed in \textbf{a}: a magnet in one unit and a Hall-effect sensor in its neighbor measure the relative motion of the two units (left); side view (right).
        \textbf{c}, Voltage of each sensor, relative to its resting value, during presses at the neighboring locations 8 to 11 (gray bands), from the same training recording. Vertical lines mark the times of the photographs in \textbf{a}; bars on the right give the scale of each trace.
        \textbf{d}, Accuracy $A$ on the unseen test recordings versus L-BFGS iteration (logarithmic axis), for $N_\mathrm{S}=2$ to $6$ sensors, each trained with its own penalty $\lambda$ (Eq.~\eqref{eq:ce_loss}); the listed sensor subsets are the best of each size, and $\lambda$ is chosen by cross-validation on the training recordings (Supplementary Section~\ref{si-sec:subsets}).
        \textbf{e}, Confusion matrix on the test samples for $N_\mathrm{S}=6$: percentage of the samples of each true class assigned to each predicted class. The diagonal entries are the accuracies per class; their average, weighted by the number of samples per class, is $A$.
        \textbf{f}, True (gray) and predicted touch location during one test recording of 16 presses, with $N_\mathrm{S}=4$ (top) and $N_\mathrm{S}=6$ (bottom) sensors; colors as in \textbf{d}. Supplementary Video~\ref{si-vid:tactile} shows a training recording followed by a test recording.
    }
    \label{fig:fig_2}
\end{figure*}

Unlike previous tactile skins and metamaterials with sparse sensors, which rely on neural networks running on digital computers to decode their signals~\cite{hu2024largearea,xu2025sandwich,na2026sensing}, our approach harnesses structural nonlinearities to perform computation and requires only a linear readout to decode the resulting signals.
Specifically, we consider a planar rotating-squares MM: a 3D-printed $20\!\times\!5$ array of nearly rigid polylactic acid (PLA) squares connected at their vertices by thin, flexible thermoplastic polyurethane (TPU) ligaments (Supplementary Section~\ref{si-sec:metamaterial_sample}).
We fix the bottom edge to a rigid base, and load the metamaterial by pressing a finger against one of the 20 squares in the top row (Fig.~\ref{fig:fig_2}a).
Six Hall-effect sensors are embedded within the array (S1--S6 in Fig.~\ref{fig:fig_2}a, left).
Each pairs a magnet in one unit with a Hall-effect sensor in a neighboring unit to measure their relative motion (Fig.~\ref{fig:fig_2}b and Supplementary Section~\ref{si-sec:sensors}).

With ideal hinges, the metamaterial would behave as a single degree-of-freedom mechanism, with all squares rotating by the same amount in response to a press on its top surface.
Hinge elasticity, however, introduces a spatial gradient in deformation~\cite{coulais2018characteristic}: units closest to the contact point rotate the most, and the deformation decays with distance (Fig.~\ref{fig:fig_2}a).
Each contact location therefore produces a distinct signature across the sensor array.
Fig.~\ref{fig:fig_2}c shows the low-pass-filtered voltage changes relative to rest, $\Delta v^\mathrm{S}_j$ (Supplementary Section~\ref{si-sec:preprocessing}), for all six sensors ($j=1,\dots,6$) during presses on four units, numbered 8--11 in Fig.~\ref{fig:fig_2}a-left.
A press changes the output voltages of most sensors by up to about \qty{16}{\milli\volt}, with distinct patterns even for adjacent contact locations.

Next, we investigate whether a linear readout can identify the contact location by assigning the sensor signals at each instant to one of 21 classes: one for each of the 20 units in the top row ($c=1,\dots,20$) and one for no contact ($c=0$).
Towards this end, for each class $c$ and time instant $t_n$, we compute a score $z_c$ as a weighted sum of the recorded sensor voltages,
\begin{equation}
    z_c(t_n) = \sum_{j=1}^{N_\mathrm{S}} w_{cj} \Delta\!v^\mathrm{S}_j(t_n) + b_c,
    \label{eq:readout}
\end{equation}
where  $N_\mathrm{S}=6$ is the number of sensors, $\Delta\!\bm{v}^\mathrm{S}(t_n)=\{\Delta\!v_1^\mathrm{S}(t_n), \dots, \Delta\!v_6^\mathrm{S}(t_n)\}$ and weight $w_{cj}$ sets how much, and with what sign, sensor $j$ contributes to the score of class $c$, and $b_c$ is a constant offset.

To learn the weights $w_{cj}$ and offsets $b_c$, we use a dataset that pairs the location of the unit pressed in the top row of the MM, extracted from four training videos (snapshots shown in Fig.~\ref{fig:fig_2}a), with the corresponding sensor signals (experimental setup in Supplementary Fig.~\ref{si-fig:skin_setup}).
Training relies solely on this dataset and requires no model of the metamaterial mechanics.
We convert the scores defined in Eq. \eqref{eq:readout} into class probabilities using the softmax function,
\begin{equation}
    p_c(t_n) = \frac{\exp[z_c(t_n)]}{\sum_{c'=0}^{20} \exp[z_{c'}(t_n)]},
    \label{eq:softmax}
\end{equation}
Together, Eqs. \eqref{eq:readout} and  \eqref{eq:softmax} define a multinomial logistic regression  problem~\cite{bishop2006pattern,goodfellow2016deep}.
Training adjusts the weights $w_{cj}$ and offsets $b_c$ to minimize the class-weighted cross-entropy loss with a penalty on the weights~\cite{bishop2006pattern,goodfellow2016deep},
\begin{equation}
    \begin{aligned}
        \mathcal{L}_\mathrm{sense} = -\frac{\sum_{n=1}^{N_\mathrm{train}} N_{c_\mathrm{true}(t_n)}^{-1} \log p_{c_\mathrm{true}}(t_n)}{\sum_{n=1}^{N_\mathrm{train}} N_{c_\mathrm{true}(t_n)}^{-1}} & \\
        {} + \lambda \sum_{c=0}^{20} \sum_{j=1}^{N_\mathrm{S}} \sigma_j^2 w_{cj}^2,                                                                                                                 &
    \end{aligned}
    \label{eq:ce_loss}
\end{equation}
where $N_\mathrm{train}$ denotes the total number of time samples, and $N_c$ denotes the number of these time samples assigned to class $c$.
For each time sample $t_n$, $c_\mathrm{true}(t_n)\in\{0,\dots,20\}$ is the true class determined from the training videos, and $p_{c_\mathrm{true}(t_n)}(t_n)$ is its predicted probability via the measured voltages.
Weighting each sample by the inverse of its class count gives each class equal total weight in the cross-entropy loss.
The second term penalizes the size of the standardized weights $\sigma_j w_{cj}$, where $\sigma_j$ is the standard deviation of sensor signal $\Delta v^\mathrm{S}_j$ over the training samples; the offsets are not penalized.
We select the regularization parameter $\lambda$ separately for each sensor subset by cross-validation on the training recordings (Supplementary Section~\ref{si-sec:subsets}).

We minimize $\mathcal{L}_\mathrm{sense}$ using the quasi-Newton method L-BFGS~\cite{liu1989limited} (Supplementary Section~\ref{si-sec:training}).
Once trained, the readout identifies contact using only the instantaneous sensor voltages, with no memory of previous inputs.
In particular, the predicted contact location at time $t_n$ is the one resulting in the largest entry of $\mathbf{z}(t_n)=[z_0(t_n),\dots,z_{20}(t_n)]$ in Eq.~\eqref{eq:readout}, i.e. $c_\mathrm{predicted}(t_n)=\arg\max_c z_c(t_n)$.

To evaluate the readout on two unseen test recordings, we define the accuracy $A$ as the fraction of time samples assigned to the correct class.
Figure~\ref{fig:fig_2}d shows $A$ as a function of L-BFGS iteration for all six sensors and for the best subsets of two to five sensors, selected by cross-validation on the training recordings (Supplementary Section~\ref{si-sec:subsets}).
The converged readout reaches $A = \qty{87}{\percent}$ with all six sensors.
The accuracy decreases as sensors are removed, reaching \qtylist{85;79;70;51}{\percent} with five, four, three, and two sensors, respectively (Supplementary Table~\ref{si-tab:results}).

Based on these results, we use all six sensors and examine how classification errors are distributed across contact locations by computing the confusion matrix (Figure~\ref{fig:fig_2}e; Supplementary Fig.~\ref{si-fig:confusion}).
The diagonal entries of this matrix give the accuracy for each class, and their average, weighted by the fraction of test samples in each class, gives the overall accuracy $A$.
The off-diagonal entries indicate the fraction of samples of each true class assigned to each incorrect class.
The confusion matrix shows that the errors are local: \qty{98}{\percent} of press samples are assigned to within one square of the pressed one and \qty{99}{\percent} to within two, and most of the remaining errors are calls of no touch rather than a distant square (Supplementary Section~\ref{si-sec:metrics}).

The readout's accuracy is further illustrated in Fig.~\ref{fig:fig_2}f, which compares the true and predicted contact locations over time for a test recording comprising 16 presses over two minutes.
With four sensors (top), the readout still follows the sequence of presses, but some presses show longer deviations to neighboring locations.
With all six sensors (bottom), the predictions closely track the true locations, with errors typically limited to brief switches to an adjacent square during a press or intermittent alternation between no touch and contact during pauses between presses.
Supplementary Video~\ref{si-vid:tactile} shows a training recording followed by a test recording.

\section*{Closing the loop on MM--environment interactions}
\begin{figure*}[htb]
    \centering
    \includegraphics[width=\textwidth]{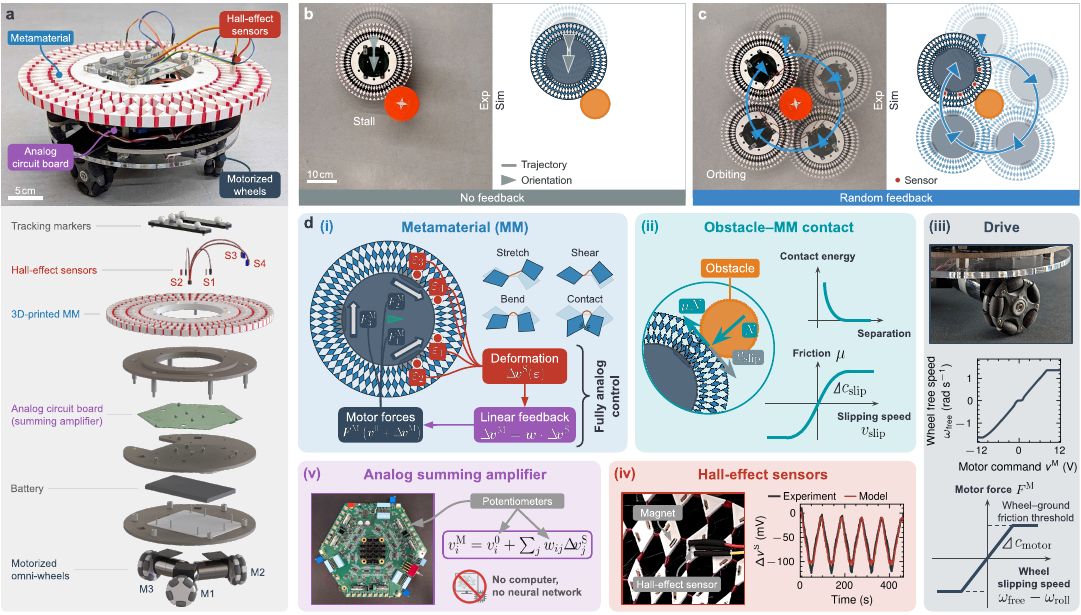}
    \caption{\textbf{A mechanical metamaterial closes the loop between a mobile robot and its environment.}
        \textbf{a}, The robot (top) and its exploded view (bottom): a 3D-printed MM ring on a three-wheeled omnidirectional base, with four Hall-effect sensors, an analog circuit board and a battery. The tracking markers serve only to record trajectories and play no role in the loop.
        \textbf{b}, No feedback: the robot drives into the obstacle and stalls. Experiment (left) and simulation with the model in \textbf{d} (right).
        \textbf{c}, Random feedback: the robot orbits the obstacle without breaking free. Experiment (left) and simulation (right). Snapshots are matched between experiment and simulation by distance traveled, not by time. Supplementary Video~\ref{si-vid:robot_single_obstacle} shows the trials in \textbf{b} and \textbf{c} in motion.
        \textbf{d}, Model of the closed loop used to train the feedback gains $\bm w$. (i) The motor forces $\bm F^\mathrm{M}$ drive the robot and a collision deforms the ring; the deformation $\bm\varepsilon$ induces sensor voltage changes $\Delta\bm v^\mathrm{S}$, and the linear feedback adds $\Delta\bm v^\mathrm{M}=\bm w\cdot\Delta\bm v^\mathrm{S}$ to the baseline drive $\bm v^0$. Ligaments resist stretch, shear and bend, and neighboring units can come into contact. (ii) Obstacle contact: a contact energy that rises steeply as the separation closes, and a regularized Coulomb friction. (iii) Motor model: free wheel speed versus motor command $v^\mathrm{M}$ (top) and wheel force versus slip, limited by wheel--ground friction (bottom). (iv) Sensor model; experiment (black) and model (red). (v) The analog board housing the potentiometers used to set the baseline voltages $v^0_i$ and the gains $w_{ij}$.
    }
    \label{fig:fig_3}
\end{figure*}

The results in Fig.~\ref{fig:fig_2} demonstrate that the MM can identify contact locations using a few sensors and a linear readout.
Next, we use this capability to close the sense--compute--act loop: the readout drives an action that changes what the MM senses next.
We demonstrate this feedback loop through autonomous, programmable robotic navigation in an unknown environment containing obstacles.

To this end, we wrap the MM architecture shown in Fig.~\ref{fig:fig_2}a into a ring of $60\!\times\!3$ units with an outer radius of \qty{155}{\milli\metre} and an inner radius of \qty{80.7}{\milli\metre}, surrounding a mobile platform equipped with three motorized omni-wheels, M1--M3, spaced by \ang{120} (Fig.~\ref{fig:fig_3}a; Supplementary Section~\ref{si-sec:robot_fabrication}).
The inner edge of the ring is attached to a rigid core housing an analog circuit board and a battery, while its outer edge remains free to deform upon contact.
Four Hall-effect sensors, S1--S4, are embedded in the ring to measure this deformation and are arranged symmetrically about the axis passing through M3 and the center of the ring (Supplementary Fig.~\ref{si-fig:robot_sensorized_ring}).
The analog board converts the sensor signals directly into motor commands through a linear feedback rule
\begin{equation}
    v^\mathrm{M}_i=v^0_i+\sum_j w_{ij}\Delta\!v^\mathrm{S}_j,
    \label{eq:feedback}
\end{equation}
where the baseline voltages $\bm v^0$ drive the robot in a straight line along the axis passing through M3 and the center of the ring, and the weighted sensor signals modify its motion in response to contact.
Each motor voltage has the same mathematical form as the tactile readout in Eq.~\eqref{eq:readout}, with the baseline voltage $v^0_i$ replacing the offset $b_c$.
The gains $w_{ij}$ are set using potentiometers and range from $-250$ to $250$, allowing each sensor to increase or decrease the voltage supplied to any motor.
The feedback loop operates entirely without a computer: the board computes only linear, memoryless weighted sums implemented with a fully analog circuit (Supplementary Section~\ref{si-sec:robot_analog_board}).
Thus, any nonlinear relationship between contact and motor commands originates in the physical sensing process, through contact mechanics, deformation of the MM, and the response of its embedded sensors.

With all feedback gains set to zero, $w_{ij}=0$, the robot stalls upon contact with a single cylindrical obstacle and remains stationary against it, as the MM compresses and the wheels slip (Fig.~\ref{fig:fig_3}b, left; Supplementary Video~\ref{si-vid:robot_single_obstacle}).
Next, we assign a set of random, nonzero values to the gains $w_{ij}$.
Contact now triggers a continuous feedback loop: deformation modifies the motor voltages, causing the robot to slide along the obstacle; this motion shifts the contact location and the resulting deformation, further modifying the motion.
The robot ultimately settles into a stable limit cycle, `orbiting' around the obstacle, maintaining contact throughout (Fig.~\ref{fig:fig_3}c, left; Supplementary Video~\ref{si-vid:robot_single_obstacle}).

Having established that contact-mediated feedback reshapes the robot's trajectory, we next investigate whether the feedback gains can be chosen to produce a desired maneuver, such as preserving the initial direction of motion after contact with an obstacle or executing a \ang{90} turn after each obstacle encounter.
In the tactile experiment, as in PRC for robotic gaits~\cite{caluwaerts2013locomotion,bhovad2021physical,zhao2013spine,hasegawa2024takorobo}, the readout is trained to reproduce a known target output.
Here, however, only the desired outcome is specified: the motor commands needed to steer the robot through contact with an obstacle are not known a priori, and the feedback gains themselves alter the contacts the robot subsequently encounters.
Training thus becomes a search over the gains $w_{ij}$ of Eq.~\eqref{eq:feedback}, in which each candidate set of gains is scored by the outcome of its collisions.
Such a search could in principle run on the robot, but it requires evaluating hundreds of candidate sets, each over several obstacle collisions, and manually setting the gains on the potentiometers for each candidate.
To make training feasible, we instead implement a computational model of the closed-loop system dynamics, use it to discover the optimal feedback gains, and set these optimal gains on the potentiometers of the analog board (Fig.~\ref{fig:fig_3}d).
A detailed description of the model is provided in Supplementary Section~\ref{si-sec:robot_model}.

At the core of our model, the MM is represented as rigid units connected by ligaments that resist stretching, shearing, and bending, with contact between neighboring units~\cite{bordiga2024automated} (Fig.~\ref{fig:fig_3}d(i)).
The ligament stiffnesses are fitted to force--displacement data from static indentation tests (Supplementary Fig.~\ref{si-fig:robot_ring_indentation}).
We also account for the viscosity of the TPU ligaments by damping their stretching, shearing and bending, which lets the model capture the quasistatic contact between the MM and an obstacle.
Contact between the MM and rigid cylindrical obstacles is described by a smooth interaction energy that increases steeply as their separation decreases.
Sliding along an obstacle is modeled using a regularized Coulomb friction law, whose friction coefficient saturates at $\mu$ above a slip speed $c_\mathrm{slip}$ (Fig.~\ref{fig:fig_3}d(ii)).
The wheels enter the model through the driving forces $\bm F^\mathrm{M}$ they exert on the robot: each motor voltage $v_i^\mathrm{M}$ sets the free speed of its wheel, which we measure experimentally, and the wheel pushes the robot with a force that grows with its slip and is limited by wheel--ground friction (Fig.~\ref{fig:fig_3}d(iii); Supplementary Section~\ref{si-sec:robot_model_motors} and Supplementary Fig.~\ref{si-fig:robot_motors}).
An experimentally characterized sensor model maps the relative motion between each magnet and its Hall-effect sensor to a voltage, reproducing the measured signals (Fig.~\ref{fig:fig_3}d(iv); Supplementary Figs.~\ref{si-fig:robot_sensor_characterization} and~\ref{si-fig:robot_sensor_validation}).
Finally, the feedback of Eq.~\eqref{eq:feedback} converts the sensor voltages into motor commands, closing the loop (Fig.~\ref{fig:fig_3}d(v)).
The friction parameters, for the contact with the obstacle and for the wheels on the ground, are calibrated by fitting simulated trajectories to a set of collision experiments and are then held fixed (Supplementary Fig.~\ref{si-fig:robot_calibration_trials}).
We compare the model with the experiments in Fig.~\ref{fig:fig_3}b,c and find that it qualitatively reproduces both behaviors.
The same model, with the ligament stiffnesses fitted on the ring, also reproduces the sensor signals recorded during a sweep of presses on the tactile MM of Fig.~\ref{fig:fig_2}, instrumented with two sensors, which was not used in the fit (Supplementary Fig.~\ref{si-fig:robot_metamaterial_sensor_validation}).
\begin{figure*}[htb]
    \centering
    \includegraphics[width=\textwidth]{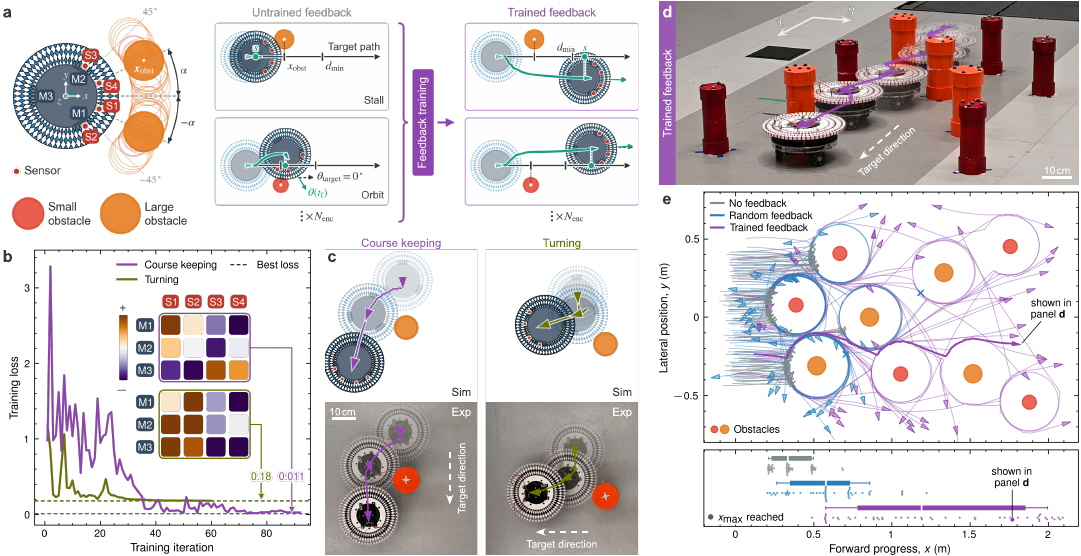}
    \caption{\textbf{Trained feedback turns contact into programmable navigation.}
        \textbf{a}, Training. Left: each of the $N_\mathrm{enc}=40$ encounters starts with the robot at the origin, oriented along $x$, and one small (red, radius \qty{44}{\milli\metre}) or large (orange, radius \qty{57}{\milli\metre}) cylinder, centered at $\bm x_\mathrm{obst}$ and placed \qty{40}{\milli\metre} from the MM ring at an angle $\alpha$ from the $x$-axis: 20 obstacles with $\abs{\alpha}$ sampled uniformly in $[\ang{0},\ang{45}]$ and their mirror images about the $x$-axis. Right: two illustrative encounters with untrained feedback, in which the robot stalls or orbits, and the same encounters with trained feedback; the robot is shown at the start (light) and at $t_\mathrm{f}$ (dark), with its trajectory (teal) and the target path (black), on which ticks mark the $x$-coordinate $x_\mathrm{obst}$ of the obstacle center and $d_\mathrm{min}$. The loss of Eq.~\eqref{eq:nav_loss} rewards a progress $s$ along the target path of at least $d_\mathrm{min}$, past the obstacle, with a final orientation $\theta(t_\mathrm{f})$ equal to the target $\theta_\mathrm{target}$. The encounters are simulated in parallel for every candidate gain set proposed by the optimizer.
        \textbf{b}, Loss $\mathcal{L}_\mathrm{nav}$ of the best candidate in each training iteration, for course keeping, $\theta_{\mathrm{target},k}=\ang{0}$ (purple), and turning, $\theta_{\mathrm{target},k}=-\operatorname{sgn}(\alpha_k)\,\ang{90}$ (olive); the dashed lines mark the best losses. Insets: trained gains $w_{ij}$ from the sensors S1--S4 (columns) to the motors M1--M3 (rows), for course keeping (top) and turning (bottom); the color scale spans $-250$ (dark purple) to $250$ (dark orange).
        \textbf{c}, Trained feedback against a single obstacle, for course keeping (left) and turning (right), in simulation (top) and experiment (bottom); compare with Fig.~\ref{fig:fig_3}b,c. Snapshots are matched by distance traveled. Supplementary Video~\ref{si-vid:robot_course_keeping_turning} shows both maneuvers with the obstacle on either side of the robot.
        \textbf{d}, Course keeping in an unseen obstacle field, overlaid snapshots of one experiment; the target direction is along $x$.
        \textbf{e}, Top: trajectories of all trials, $n=50$ per condition, without feedback (gray), with random feedback (blue) and with trained feedback (purple); arrowheads mark the final orientation, crosses a stall; small (red) and large (orange) cylinders as in \textbf{a}. Bottom: maximum forward progress $x_{\max}$ of each trial; boxes span the quartiles, the white line marks the median, and whiskers span the 10th to 90th percentiles. The trial in \textbf{d} is highlighted. Supplementary Video~\ref{si-vid:robot_obstacle_field} shows the trial in \textbf{d} and one trial for each of the other two conditions in motion.
    }
    \label{fig:fig_4}
\end{figure*}

Next, we use the validated model to train the gains for a maneuver that is specified only by its outcome.
We first target a maneuver in which the robot resumes its original direction of motion after each obstacle encounter, which we call course keeping.
In this maneuver, the orientation of the robot, $\theta$ (measured counterclockwise from the $x$-axis), should approach the target value $\theta_\mathrm{target}=\ang{0}$ after a collision.
For training, the robot starts at the origin, oriented along the positive $x$-axis, and encounters a single obstacle.
The obstacle radius is selected with equal probability from two values: \qty{44}{\milli\metre} and \qty{57}{\milli\metre}.
The obstacle is positioned with an initial gap of \qty{40}{\milli\metre} between its surface and the MM ring, at an angle $\alpha$, measured counterclockwise from the $x$-axis, with $\abs{\alpha}$ sampled uniformly in the interval $[\ang{0}, \ang{45}]$ (Fig.~\ref{fig:fig_4}a).
We sample 20 obstacle configurations and mirror them about the $x$-axis, yielding a symmetric training set of $N_\mathrm{enc}=40$ collisions.

We simulate each encounter for a time $t_\mathrm{f}=\qty{25}{\second}$ and evaluate the outcome using two quantities: the final orientation of the robot, $\theta(t_\mathrm{f})$, and its progress, $s$, along the target path, which consists of a horizontal segment leading to the obstacle, followed by a straight segment rotated by $\theta_{\mathrm{target}}$ relative to the $x$-axis (Fig.~\ref{fig:fig_4}a).
Both quantities are needed because a stalled robot (Fig.~\ref{fig:fig_3}b) keeps its orientation perfectly, while a robot that only maximizes its progress may leave the obstacle at any orientation.
We combine these quantities, $s_k$ and $\theta_k(t_\mathrm{f})$ for the $k$-th encounter, in the loss
\begin{equation}
    \begin{split}
        \mathcal{L}_\mathrm{nav} = \frac{1}{N_\mathrm{enc}} \sum_{k=1}^{N_\mathrm{enc}} \Bigl\{ & \Bigl[\max\Bigl(0,\,1-\frac{s_k}{d_{\mathrm{min},k}}\Bigr)\Bigr]^2        \\
                                                                                                & + \bigl[\theta_k(t_\mathrm{f})-\theta_{\mathrm{target},k}\bigr]^2\Bigr\},
    \end{split}
    \label{eq:nav_loss}
\end{equation}
where $d_{\mathrm{min},k}$ is the distance that takes the robot past the $k$-th obstacle and $\theta_{\mathrm{target},k}$ is the target orientation of the $k$-th encounter (Fig.~\ref{fig:fig_4}a; Supplementary Section~\ref{si-sec:robot_feedback_training}).
For course keeping, $\theta_{\mathrm{target},k}=\ang{0}$ for every encounter.
The first term penalizes insufficient progress and vanishes once $s_k$ reaches $d_{\mathrm{min},k}$, whereas the second term penalizes deviations from the target orientation.

We minimize the loss defined by Eq.~\eqref{eq:nav_loss} with the covariance matrix adaptation evolution strategy (CMA-ES)~\cite{hansen2001completely,hansen2023cma,hansen2026cmaes}: each iteration samples a population of candidate gain sets, and each candidate is scored by simulating the 40 encounters in parallel (Supplementary Section~\ref{si-sec:robot_feedback_training}).
The loss of the best candidate drops within about 40 iterations and settles at 0.011 (Fig.~\ref{fig:fig_4}b).
The resulting 12 gains (Fig.~\ref{fig:fig_4}b, top inset) constitute the entire controller, and two features of their structure stand out.
The rear wheel, M3, whose thrust is purely lateral, receives negative gains from the two sensors on the right of the axis of motion, S1 and S2, and positive gains from the two on its left, S3 and S4 (Fig.~\ref{fig:fig_4}a), so that a collision on the left thrusts the rear of the robot to the right, away from the obstacle, and a collision on the right thrusts it to the left.
The two front wheels, M1 and M2, which provide the forward drive, receive gains of both signs, positive from S1 and negative from S4, so that the forward thrust is modulated during the collision.

We implement the identified gains (Supplementary Table~\ref{si-tab:robot_navigation_gains}) by adjusting the potentiometers, leaving the rest of the robot unchanged, and test it against the same obstacle used in Fig.~\ref{fig:fig_3}b,c.
With these gains, the robot passes the obstacle and resumes its original direction of motion (Fig.~\ref{fig:fig_4}c, bottom left) in agreement with the model predictions (Fig.~\ref{fig:fig_4}c, top left), without stalling or orbiting (Supplementary Video~\ref{si-vid:robot_single_obstacle}).
Moreover, we evaluate the trained gains in an environment not used during training.
We arrange nine obstacles of both considered radii in a configuration that was never simulated (Fig.~\ref{fig:fig_4}d).
We compare three conditions: trained feedback, no feedback, and a set of random feedback gains (Supplementary Section~\ref{si-sec:robot_navigation}).
For each condition, we conduct 50 trials with starting positions spanning the width of the field and the robot initially oriented along the $x$-axis (Fig.~\ref{fig:fig_4}e; Supplementary Video~\ref{si-vid:robot_obstacle_field}).
Without feedback, the robot stops at the first obstacle it encounters.
With the random gains, it orbits that obstacle without progressing further.
With the trained gains, the robot navigates successive obstacles: each contact redirects it around the obstacle, after which the feedback restores its original direction of motion.
As a result, the robot travels much farther into the field with the trained gains than without feedback or with the random gains, as measured by its maximum forward progress, $x_{\max}$ (Fig.~\ref{fig:fig_4}e, bottom).
Furthermore, simulations of these 150 trials reproduce the differences between the three conditions (Supplementary Section~\ref{si-sec:robot_obstacle_field} and Supplementary Fig.~\ref{si-fig:robot_obstacle_field_trials}).

To show that the policy can be reprogrammed, we next target a different maneuver, in which the robot turns \ang{90} away from each obstacle it encounters.
For this turning maneuver, we set $\theta_{\mathrm{target},k}=-\operatorname{sgn}(\alpha_k)\,\ang{90}$, where $\alpha_k$ is the angle of the $k$-th obstacle, so that the robot turns to its right when the obstacle is on its left ($\alpha_k>0$; Fig.~\ref{fig:fig_4}a) and to its left otherwise.
Minimizing Eq.~\eqref{eq:nav_loss} over the same 40 encounters yields a second set of gains (Fig.~\ref{fig:fig_4}b, bottom inset).
The gains for the rear wheel (M3) have signs opposite to those for course keeping.
As a result, on contact with an obstacle on its left, the rear wheel drives the back of the robot to the left, toward the obstacle, which swings its front to the right, away from it.
We set the potentiometers to these gains and test the robot against the same obstacle used in Figs.~\ref{fig:fig_3}b,c and~\ref{fig:fig_4}c.
The contact that previously preceded a return to the original course (Fig.~\ref{fig:fig_4}c, left) now triggers a quarter turn: the robot touches the obstacle on its left and turns right, in both simulation and experiment (Fig.~\ref{fig:fig_4}c, right; Supplementary Video~\ref{si-vid:robot_course_keeping_turning}).
Additional trials from different starting positions, in experiment and simulation, are reported in Supplementary Fig.~\ref{si-fig:robot_single_obstacle_trials}.

Overall, these results show that reprogramming the robot's behavior can be achieved by adjusting a few potentiometers, with nothing changed in its body.

\begin{figure}[htb]
    \centering
    \includegraphics[width=\linewidth]{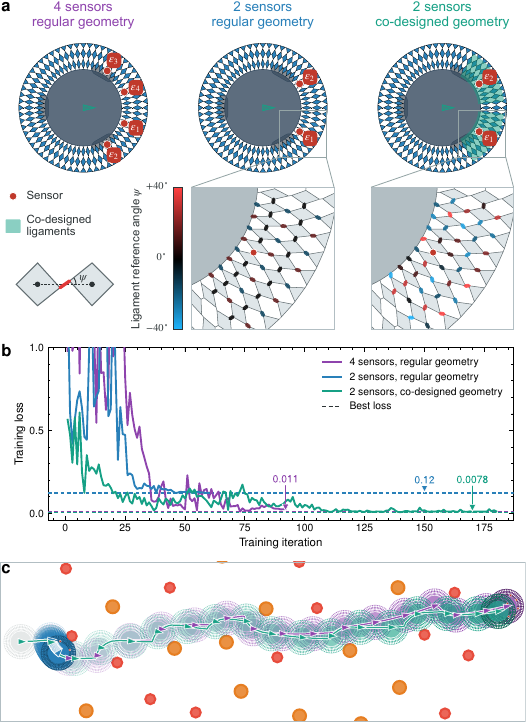}
    \caption{\textbf{Co-designing metamaterial geometry and feedback allows efficient sensor utilization.}
        \textbf{a}, Three simulated robots trained for course keeping: four sensors on the regular geometry, as in Fig.~\ref{fig:fig_4} (left); two sensors on the regular geometry (middle); and the same two sensors with the ligament reference angles $\psi$ in the shaded patches optimized together with the gains (right). Zooms: ligaments around one sensor, colored by $\psi$, the angle of an undeformed ligament from the line through the two units it joins (sketch).
        \textbf{b}, Loss $\mathcal{L}_\mathrm{nav}$ of the best candidate in each training iteration; dashed lines mark the best losses.
        \textbf{c}, The three robots simulated in the same unseen obstacle field, with snapshots every \qty{12}{\second}; colors as in \textbf{a}. The four-sensor and co-designed robots cross the field, whereas, from this start, the two-sensor robot on the regular geometry does not get past the first obstacle. Supplementary Fig.~\ref{si-fig:robot_codesign_start_sweep} shows this comparison for a sweep of starting positions.
    }
    \label{fig:fig_5}
\end{figure}

\section*{Discussion and outlook}
To summarize, we have shown that a flexible MM with a few embedded sensors and a linear readout can both sense contact and act on it.
In its planar form, the MM transforms a local touch into a pattern of deformation that a few sensors can capture, and a weighted sum of their signals can identify the touch location, without needing one sensor per location~\cite{mohammadi2021flexible,gong2021metasense,riley2022neuromorphic} and without a neural network to decode the signals~\cite{hu2024largearea,xu2025sandwich,na2026sensing}.
Wrapped around a mobile robot, the same MM architecture closes the sense--compute--act loop: four sensors and an analog circuit that only outputs weighted sums of their signals steer the robot through an obstacle field it has never encountered.
The nonlinear computation of this control task takes place in the deformation of the MM itself, so that no digital processor is needed in the feedback loop.
To our knowledge, this is the first demonstration of an MM acting as both the sensory system and the controller of a fully autonomous robotic agent.
The robot's behavior is reprogrammable without altering the MM: whereas reprogrammable MMs typically change their response by switching the state of their units~\cite{wu2026remorphable}, here retraining the gains alone makes the same robot execute a \ang{90} turn instead of maintaining its initial direction.

While our emphasis in this work has been on programming the robot's behavior through the readout of an MM with fixed \textit{regular} geometry, the use of MMs itself offers an intriguing opportunity: in contrast to unstructured materials, the MM response can be optimized by tuning its geometry~\cite{bordiga2024automated,deng2022inverse}.
As the geometry shapes how contact deforms the MM around the sensors, tuning it could make each sensor signal more effective for the control task.
To probe this opportunity, we simulate a robot with two sensors instead of four (Fig.~\ref{fig:fig_5}a) and ask whether tuning the MM geometry can compensate for the missing sensors.
With the regular geometry, the trained two-sensor robot navigates less reliably: the loss after training stays an order of magnitude above that reached with four sensors (Fig.~\ref{fig:fig_5}b), and the robot stalls more often and progresses less far through an unseen obstacle field (Fig.~\ref{fig:fig_5}c; Supplementary Fig.~\ref{si-fig:robot_codesign_start_sweep}).
Optimizing the ligament reference angles around the sensors together with the gains (Fig.~\ref{fig:fig_5}a, zooms; Supplementary Section~\ref{si-sec:robot_codesign}) brings the loss on par with that of the four-sensor robot (Fig.~\ref{fig:fig_5}b), and the co-designed robot stalls less often and progresses further through the obstacle field (Fig.~\ref{fig:fig_5}c; Supplementary Fig.~\ref{si-fig:robot_codesign_start_sweep}).
These simulations suggest that co-designing the MM and its feedback can shift more of the computation into the architecture, so that fewer sensors reach the same performance.

Beyond these results, our approach opens a new synergy between MMs and robotics, in which reflexive control no longer requires dense sensor networks and power-hungry digital inference but is outsourced to the robot's own passive, architected body.

\section*{Supplementary Information}
The Supplementary Information and Supplementary Videos cited in the text will be made available upon publication.

\section*{Data availability}
All the data necessary to reproduce the findings in this work will be made available via Zenodo upon publication.

\section*{Code availability}
All the source code developed for this work will be made available as open source on GitHub upon publication.

\acknow{
    This work was supported by the NSF grants DMR-2011754 and OAC-2118201 and ARO MURI program W911NF-22-1-0219.
    C.B. was supported by the Swiss National Science Foundation (SNSF) through a Postdoc Mobility fellowship (P500PT 217673/1).
    S.J. acknowledges support from Independent Research Fund Denmark (DFF 10.46540/6222-00016B), the Novo Nordisk Foundation (NNF 25OC0100006), and travel grants from Otto Mønsted Foundation and William Demant Foundation.
    F.M. and M.P.B. acknowledge support the Office of Naval Research (ONR N00014-23-1-2654).
    We thank Yichu Jin and Oluwaseun Araromi for their initial efforts to sensorize the metamaterial, and Eder Medina for valuable early discussions on metamaterials for sensing.
    We also thank Jackson K. Wilt for his help with 3D printing of the metamaterials and Jian Zhimo for help on initial exploratory tactile sensing experiments.
    Finally, we thank Leon M. Kamp, Adel Djellouli and Yue Sun for insightful discussions.
}
\showacknow{} %

\end{document}